\documentclass[journal]{IEEEtran}

\usepackage{amsmath,amssymb}
\usepackage{graphicx}
\usepackage{cite}
\usepackage[caption=false,font=footnotesize]{subfig}
\usepackage{multirow}
\usepackage{url}
\usepackage{balance}

\begin{document}

\title{Distortion-Aware Quantization Index Modulation for Image Watermarking}

	\author{Chuntao~Lin and Shijun~Xiang
	\thanks{Chuntao~Lin and Shijun~Xiang are with the College of Information Science and Technology, Jinan University, Guangzhou 510632, China (e-mail: chuntao\_lin@qq.com, Shijun\_Xiang@qq.com).}}

\maketitle

\begin{abstract}
In quantization index modulation, the labeling from message symbols to lattice cosets is usually preset, ignoring the image content and the message statistics. Content-aware key-aided semi-blind watermarking methods adjust the labeling by the host statistics to reduce the embedding distortion, but the cost built on hit frequencies characterizes the distortion only indirectly. This letter treats the labeling as the optimization object and proposes distortion-aware quantization index modulation for image watermarking. The cost matrix is built from the image-estimated average coset distortion and the symbol prior given by the message source to directly characterize the expected embedding distortion, and minimum cost matching yields the labeling that minimizes it. Experiments on two datasets show that, compared with conventional and content-aware quantization index modulation, the proposed algorithm reduces the embedding distortion and improves the imperceptibility without loss of noise robustness.
\end{abstract}



\section{Introduction}

\IEEEPARstart{D}{igital} watermarking embeds a message into text, image, audio, and video media \cite{shi2024robust, huang2007optical, tang2024dww, zhang2025hifimsfa, wen2024robust, tong2024enhancing, chen2023fast, yang2024adaptive} without noticeably changing the perceptual quality of the host, and supports copyright authentication, content forensics, and integrity verification \cite{zhang2024editguard,kirchenbauer2023watermark,sun2026semantic}.

Among embedding schemes, quantization index modulation (QIM) \cite{chen2001quantization} is a representative class of quantization-based watermarking methods, where each message symbol is assigned a quantizer. The embedder quantizes the host vector to the nearest lattice point of the quantizer assigned to the symbol to be embedded, and the extractor decides the symbol from the distances between the observed vector and the nearest lattice point of each quantizer. Several branches have been developed. Angular quantization acts on phase angles or their differences and achieves gain invariance \cite{ourique2005angle,zareian2012adaptive,cai2015difference}. Transform-domain methods quantize discrete cosine transform (DCT) coefficients, discrete wavelet transform (DWT) coefficients, tensor decomposition coefficients, or other transform-domain quantities, for robustness against common signal processing \cite{kricha2023robust,feng2016robust,comesana2006impact,huang2010video,zhu2014normalized}. Lattice-based methods design quantizers by lattice theory for higher quantization efficiency \cite{lyu2023optimized,lyu2022better,lin2021lattice,qin2023lattice}. These branches mainly improve the embedding itself. Host statistics and the symbol prior are available before embedding, yet they are not well exploited, so that the embedding distortion cannot be further reduced.

Key-aided semi-blind watermarking, represented by content-aware QIM (CA-QIM) \cite{mao2023content}, reduces embedding distortion by counting how often host vectors fall into each coset and adjusting the symbol–coset correspondence accordingly. The correspondence is transmitted as the key, so a legitimate receiver can restore it and decode the message without the original image, while a third party without the key cannot. This makes the scheme applicable to copyright protection and content authentication, and the principle extends to physical-layer steganography \cite{tang2023content} and content-aware syndrome trellis codes \cite{mao2024optimizing}.

A limitation of this hit-frequency criterion, however, is that it counts how many host vectors fall into each coset rather than the average squared distortion incurred when requantizing them to that coset. Because the distance from each host vector to the coset is ignored, two cosets with identical hit frequencies may still yield different average squared distortions, and a high hit frequency does not necessarily imply a small average squared distortion. Consequently, a hit-frequency-based pairing does not necessarily minimize distortion, leaving room for further optimization of CA-QIM.

To address this issue, this letter proposes distortion-aware quantization index modulation (DA-QIM), which determines the symbol–coset labeling by minimizing the expected embedding distortion. The cost of each pairing is the symbol prior multiplied by the average coset distortion estimated from the host image, so the total cost of a labeling equals its expected embedding distortion, and the optimal labeling is obtained by minimum-cost perfect matching. This optimization only rearranges the symbol–coset pairing without modifying the quantizers or decision regions, thus preserving noise robustness. As in CA-QIM, the resulting data-dependent labeling is transmitted as the key and supports the same application scenarios. Experiments on two public datasets show that DA-QIM improves imperceptibility over conventional QIM and CA-QIM, while the symbol error rates remain essentially comparable under noise.

Section II describes the proposed method, Section III reports the experimental results, and Section IV concludes this letter.

\section{Proposed Method}

\subsection{Lattices and Coset Quantization}

An $N$-dimensional lattice is defined as $\Lambda=\{\mathbf{G}\boldsymbol{z}:\boldsymbol{z}\in\mathbb{Z}^{N}\}$, where $\mathbf{G}\in\mathbb{R}^{N\times N}$ is a full-rank generator matrix. 
Nearest point quantization \cite{micciancio2002complexity} is defined as
\begin{equation}
Q_\Lambda(\boldsymbol{x})=\arg\min_{\boldsymbol{\lambda}\in\Lambda}\|\boldsymbol{x}-\boldsymbol{\lambda}\| .
\label{eq:Q}
\end{equation}
QIM constructs quantizers with a pair of nested lattices \cite{conway1999sphere,zamir2014lattice}. Two lattices are nested if $\Lambda_c\subset\Lambda_f$, where $\Lambda_f$ is the fine lattice, $\Lambda_c$ is the coarse lattice, and their generator matrices satisfy
\begin{equation}
\mathbf{G}_c=\mathbf{G}_f\mathbf{J} ,
\label{eq:nest}
\end{equation}
where $\mathbf{J}$ is a subsampling matrix and $\lvert\det\mathbf{J}\rvert$ equals the number of fine lattice points in one fundamental cell of the coarse lattice. Since $\Lambda_c\subset\Lambda_f$, the quotient group $\Lambda_f/\Lambda_c$ contains $\lvert\det\mathbf{J}\rvert$ elements, and $\Lambda_f$ decomposes into $\lvert\det\mathbf{J}\rvert$ disjoint cosets
\begin{equation}
\Lambda_f=\bigcup_{j=0}^{\lvert\det\mathbf{J}\rvert-1}\Lambda_j ,
\label{eq:coset}
\end{equation}
where the $j$-th coset is
\begin{equation}
\Lambda_j=\boldsymbol{t}_j+\Lambda_c ,
\label{eq:cosetI}
\end{equation}
and $\boldsymbol{t}_j\in\Lambda_f$ is its representative, with $\boldsymbol{t}_0=\boldsymbol{0}$. Symbols correspond one to one to cosets, so one symbol carries $\log_2\lvert\det\mathbf{J}\rvert$ bits, which amounts to an embedding rate of
\begin{equation}
R=\frac{1}{N}\log_2\lvert\det\mathbf{J}\rvert
\label{eq:rate}
\end{equation}
bits per dimension. This letter uses self-similar nested lattices with $\mathbf{J}=2^{R}\mathbf{I}$, i.e., $\Lambda_c=2^{R}\Lambda_f$, and then $\lvert\det\mathbf{J}\rvert=2^{NR}$.

Quantizing a vector $\boldsymbol{x}$ to the coset $\Lambda_j$ is thus given by
\begin{equation}
Q_{\Lambda_j}(\boldsymbol{x})=Q_{\Lambda_c}(\boldsymbol{x}-\boldsymbol{t}_j)+\boldsymbol{t}_j .
\label{eq:Qi}
\end{equation}
The nearest coset decision is
\begin{equation}
\mathrm{Nb}(\boldsymbol{x})=\arg\min_{0\le j\le \lvert\det\mathbf{J}\rvert-1}\|Q_{\Lambda_j}(\boldsymbol{x})-\boldsymbol{x}\| .
\label{eq:nb}
\end{equation}
The decision regions $V_j=\{\boldsymbol{x}:\mathrm{Nb}(\boldsymbol{x})=j\}$ are pairwise disjoint and cover the space. Since $Q_{\Lambda_f}(\boldsymbol{x})$ is the nearest fine lattice point of $\boldsymbol{x}$, its coset index equals $\mathrm{Nb}(\boldsymbol{x})$, so one fine lattice quantization determines the coset decision.

Conventional QIM assigns a fixed coset $\Lambda_i$ to symbol $m_i$. This letter instead pairs $m_i$ with $\Lambda_{\pi(i)}$ by a labeling $\pi$ that depends on the host statistics and the symbol prior.

\subsection{Cost Matrix}

Actual watermark payloads are mostly textual, and their symbol probabilities are typically non-uniform \cite{shannon1951prediction}. For convenience, the prior is not set symbol by symbol but is controlled indirectly by the probability of bit $0$. The bits are independent and each takes $0$ with probability $p_0$, and symbols are formed from $B=\log_2\lvert\det\mathbf{J}\rvert$ bits with the highest bit first, so the probability of $m_i$ depends only on the number $z_i$ of zeros in its representation
\begin{equation}
q_i=p_0^{\,z_i}(1-p_0)^{\,B-z_i},\qquad i=0,\dots,\lvert\det\mathbf{J}\rvert-1 .
\label{eq:prior}
\end{equation}

Varying $p_0$ tunes the prior, with $p_0=0.5$ giving a uniform prior and smaller or larger values favoring symbols with fewer or more zeros. In practice, $p_0$ is set by the coding scheme or the source statistics.

The distortion of each coset is estimated from the host, since the watermarked image cannot be computed before the labeling is fixed. Therefore, the cost must be given for every symbol-coset pair. Suppose symbol $m_i$ is assigned to coset $\Lambda_j$. By \eqref{eq:Qi}, the host vector is quantized to $Q_{\Lambda_j}(\boldsymbol{x})$, which depends only on $\boldsymbol{x}$ and $j$ and is independent of the labeling. Its squared distortion is
\begin{equation}
\varepsilon_j(\boldsymbol{x})=\bigl\|Q_{\Lambda_j}(\boldsymbol{x})-\boldsymbol{x}\bigr\|^{2} ,
\label{eq:eps}
\end{equation}
which also depends only on $j$, since one coset causes the same distortion for all symbols. The message is independent of the host image, so averaging over the $M$ host vectors $\boldsymbol{x}(1),\dots,\boldsymbol{x}(M)$ involved in embedding gives the average coset distortion
\begin{equation}
d_j=\frac{1}{M}\sum_{k=1}^{M}\varepsilon_j\bigl(\boldsymbol{x}(k)\bigr),
\label{eq:d}
\end{equation}
which is computed from the host signal before embedding. The product of the symbol prior and the average coset distortion gives $c_{i,j}=q_i\,d_j$, so $\mathbf{C}=\boldsymbol{q}\boldsymbol{d}^{\top}$, where $\boldsymbol{q}$ and $\boldsymbol{d}$ collect the symbol priors and the average coset distortions
\begin{equation}
\mathbf{C}=
\begin{bmatrix}
c_{0,0} & \cdots & c_{0,\lvert\det\mathbf{J}\rvert-1}\\
\vdots & \ddots & \vdots\\
c_{\lvert\det\mathbf{J}\rvert-1,0} & \cdots & c_{\lvert\det\mathbf{J}\rvert-1,\lvert\det\mathbf{J}\rvert-1}
\end{bmatrix},
\label{eq:C}
\end{equation}
and $c_{i,j}$ is the cost of assigning symbol $m_i$ to coset $\Lambda_j$. Content-aware QIM builds its adjacency matrix from hit frequencies, while this work directly estimates the squared distortion. Since the symbol frequencies in embedding match the symbol priors in expectation, the expected mean squared error (MSE) of the embedding equals the sum of the assigned costs
\begin{equation}
\mathrm{MSE}(\pi)=\sum_{i=0}^{\lvert\det\mathbf{J}\rvert-1}c_{i,\pi(i)} ,
\label{eq:mse}
\end{equation}
where $\pi$ is the labeling from symbols to cosets and $\pi(i)=j$ means that symbol $m_i$ uses coset $\Lambda_j$. Minimizing \eqref{eq:mse} over $\pi$ is the optimization problem of this letter, which reduces to finding the labeling of minimum total cost.

\subsection{Minimum Cost Matching}

The labeling of DA-QIM is determined by the following assignment problem
\begin{equation}
\pi^{\star}=\arg\min_{\pi}\mathrm{MSE}(\pi)=\arg\min_{\pi}\sum_{i=0}^{\lvert\det\mathbf{J}\rvert-1}c_{i,\pi(i)} .
\label{eq:opt}
\end{equation}
Since $\mathbf{C}=\boldsymbol{q}\boldsymbol{d}^{\top}$, the cost of a labeling is the bilinear form $\boldsymbol{q}^{\top}\mathbf{P}\boldsymbol{d}$ over its permutation matrix $\mathbf{P}$, and the rearrangement inequality bounds every pairing
\begin{equation}
\sum_{t=1}^{\lvert\det\mathbf{J}\rvert}q_{(t)}d_{(t)}\le\sum_{i=0}^{\lvert\det\mathbf{J}\rvert-1}q_i d_{\pi(i)}\le\sum_{t=1}^{\lvert\det\mathbf{J}\rvert}q_{(t)}d_{(\lvert\det\mathbf{J}\rvert+1-t)} ,
\label{eq:rear}
\end{equation}
where $q_{(1)}\ge\cdots\ge q_{(\lvert\det\mathbf{J}\rvert)}$ and $d_{(1)}\le\cdots\le d_{(\lvert\det\mathbf{J}\rvert)}$ collect the symbol priors and the distortions in decreasing and increasing order. The product form holds because the message and the host are independent, and it makes $\mathbf{C}$ of rank one: pairing the $t$-th largest prior with the $t$-th smallest distortion attains the lower bound, which gives $\pi^{\star}$ in closed form. For a general cost matrix that is not of rank one, \eqref{eq:opt} is a minimum cost perfect matching, which the Hungarian algorithm \cite{kuhn1955hungarian,munkres1957algorithms} solves.

Because $\pi^{\star}$ minimizes \eqref{eq:opt} over all $\lvert\det\mathbf{J}\rvert!$ labelings, every other labeling $\pi'$ satisfies
\begin{equation}
\mathrm{MSE}(\pi^{\star})=\sum_{i=0}^{\lvert\det\mathbf{J}\rvert-1}q_i d_{\pi^{\star}(i)}\le\sum_{i=0}^{\lvert\det\mathbf{J}\rvert-1}q_i d_{\pi'(i)} ,
\label{eq:cmp}
\end{equation}
Conventional QIM and CA-QIM are special cases of \eqref{eq:cmp}. QIM takes the identity labeling, $\pi'(i)=i$. Relative to it, \eqref{eq:cmp} gives the saving
\begin{equation}
\eta=\sum_{i=0}^{\lvert\det\mathbf{J}\rvert-1}q_i\bigl(d_i-d_{\pi^{\star}(i)}\bigr)\ge0 ,
\label{eq:eta}
\end{equation}
which vanishes for a uniform symbol prior or for equal $d_j$. CA-QIM takes the labeling that maximizes the hit-frequency overlap $\sum_{i}q_i h_{\pi'(i)}$, with $h_j$ the normalized hit frequency of $\Lambda_j$. For CA-QIM, \eqref{eq:cmp} is tight only when its hit-frequency pairing happens to coincide with the minimum-distortion pairing. Otherwise, DA-QIM is strictly better.

\subsection{Embedding and Extraction}

\begin{figure}
\centerline{\includegraphics[width=0.95\columnwidth]{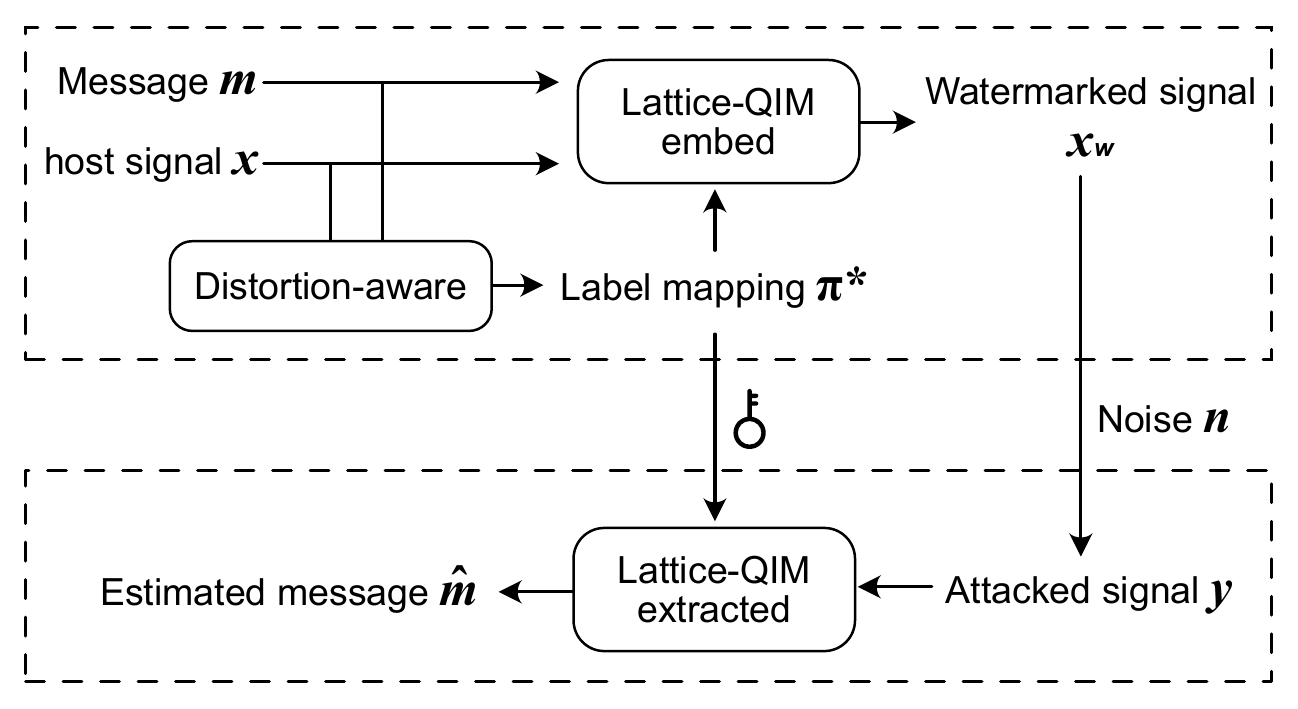}}
\caption{Embedding and extraction procedure.}
\label{fig:flow}
\end{figure}

As shown in Fig. \ref{fig:flow}, the embedder first obtains the labeling $\pi^{\star}$ from the host statistics and the symbol prior by \eqref{eq:opt}. Let $\boldsymbol{x}(1),\dots,\boldsymbol{x}(M)$ be the host vectors and $m(1),\dots,m(M)$ the symbols they carry, the $k$-th vector carrying the $k$-th symbol, $m(k)=m_i$. The $k$-th vector is quantized to the coset $\Lambda_{\pi^{\star}(i)}$ assigned by $\pi^{\star}$
\begin{equation}
\boldsymbol{x}_{w}(k)=Q_{\Lambda_c}\bigl(\boldsymbol{x}(k)-\boldsymbol{t}_{\pi^{\star}(i)}\bigr)+\boldsymbol{t}_{\pi^{\star}(i)} ,
\label{eq:embed}
\end{equation}
and the $M$ watermarked vectors form the watermarked host signal.

Assume an additive white Gaussian noise channel, so the $k$-th received vector is $\boldsymbol{y}(k)=\boldsymbol{x}_{w}(k)+\boldsymbol{n}(k)$. The extractor requires only the watermarked image and the key. It reads $\pi^{\star}$ from the key, decides the coset of $\boldsymbol{y}(k)$
\begin{equation}
\hat j(k)=\mathrm{Nb}\bigl(\boldsymbol{y}(k)\bigr),
\label{eq:decode1}
\end{equation}
and recovers the symbol through the inverse of $\pi^{\star}$
\begin{equation}
\hat m(k)=m_{(\pi^{\star})^{-1}(\hat j(k))} .
\label{eq:decode2}
\end{equation}
The labeling does not change the noise robustness of the decision rule \eqref{eq:decode1}. The decision regions are unions of Voronoi cells of $\Lambda_f$, one per point of the coset, so they depend on the lattice geometry alone. Since $\boldsymbol{x}_{w}\in\Lambda_f$ and $\boldsymbol{y}=\boldsymbol{x}_{w}+\boldsymbol{n}$, one has $Q_{\Lambda_f}(\boldsymbol{y})=\boldsymbol{x}_{w}+Q_{\Lambda_f}(\boldsymbol{n})$, and an extraction error occurs exactly when $Q_{\Lambda_f}(\boldsymbol{y})$ does not lie in the coset $\Lambda_{\pi^{\star}(i)}$ of the transmitted symbol. With $\varphi_\sigma$ the probability density of the noise $\boldsymbol{n}$, i.e. a zero-mean $N$-variate Gaussian density with covariance $\sigma^{2}\mathbf{I}$, and $\mathcal{V}_{\boldsymbol{\lambda}}$ the Voronoi cell of $\boldsymbol{\lambda}\in\Lambda_f$, the error probability is therefore
\begin{equation}
P_e=1-\sum_{\boldsymbol{\lambda}\in\Lambda_0}\int_{\mathcal{V}_{\boldsymbol{\lambda}}}\varphi_\sigma(\boldsymbol{u})\,\mathrm{d}\boldsymbol{u} ,
\label{eq:pe}
\end{equation}
where $\Lambda_0$ is the zero coset. The right-hand side contains neither $\pi$ nor $m_i$, so $P_e(\pi_1)=P_e(\pi_2)$ for any two labelings.

\section{Experimental Results}

\begin{figure}
\centering
\subfloat[Test image.]{\includegraphics[width=0.43\columnwidth]{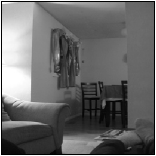}}%
\hfill
\subfloat[Cost matrix and labelings.]{\includegraphics[width=0.52\columnwidth]{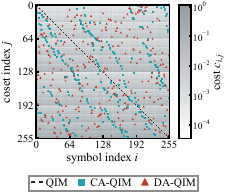}}
\caption{Labeling example of one test image.}
\label{fig:map}
\end{figure}

\begin{table}[t]
\centering
\caption{Expected distortion and quality metrics on the image of Fig. \ref{fig:map}.}
\label{tab:map}
\setlength{\tabcolsep}{4pt}
\footnotesize
\begin{tabular}{lcccc}
\hline
Method & $\mathrm{MSE}(\pi)$ & PSNR & SSIM & PRD \\[1.2pt]
\hline
QIM & 7.4177 & 39.138 & 0.92437 & 2.343 \\
CA-QIM & 5.0997 & 40.368 & 0.94514 & 2.034 \\
DA-QIM & \textbf{4.6657} & \textbf{40.723} & \textbf{0.94943} & \textbf{1.952} \\
\hline
\end{tabular}
\end{table}

\begin{table*}[!t]
\centering
\caption{Imperceptibility of the three labelings on five lattices at $R=1$ and $R=2$.}
\label{tab:lattice}
\setlength{\tabcolsep}{2pt}
\renewcommand{\arraystretch}{1.0}
\small
\begin{tabular}{@{}cc@{\hspace{9pt}} ccc @{\hspace{8pt}} ccc @{\hspace{8pt}} ccc @{\hspace{8pt}} ccc @{\hspace{8pt}} ccc@{}}
\hline
\multirow{2}{*}{Method} & \multirow{2}{*}{Rate} & \multicolumn{3}{c}{\(\mathbb{Z}\)} & \multicolumn{3}{c}{\(\mathbf{A}_{2}\)} & \multicolumn{3}{c}{\(\mathbf{A}_{3}\)} & \multicolumn{3}{c}{\(\mathbf{D}_{4}\)} & \multicolumn{3}{c}{\(\mathbf{D}_{5}\)} \\[1.2pt]
\cline{3-5}\cline{6-8}\cline{9-11}\cline{12-14}\cline{15-17}
& & PSNR & SSIM & PRD & PSNR & SSIM & PRD & PSNR & SSIM & PRD & PSNR & SSIM & PRD & PSNR & SSIM & PRD \\
\hline
QIM & \multirow{3}{*}{$R=1$} & 41.122 & 0.94628 & 1.850 & 42.296 & 0.95888 & 1.616 & 42.945 & 0.96473 & 1.500 & 43.064 & 0.96511 & 1.479 & 43.204 & 0.96599 & 1.456 \\
CA-QIM &  & \textbf{43.034} & \textbf{0.96746} & \textbf{1.484} & 43.414 & 0.96963 & \textbf{1.421} & 43.524 & 0.97004 & 1.403 & 43.831 & 0.97176 & 1.355 & 43.974 & 0.97250 & 1.332 \\
DA-QIM &  & \textbf{43.034} & \textbf{0.96746} & \textbf{1.484} & \textbf{43.416} & \textbf{0.96965} & \textbf{1.421} & \textbf{43.632} & \textbf{0.97094} & \textbf{1.386} & \textbf{43.897} & \textbf{0.97228} & \textbf{1.344} & \textbf{44.048} & \textbf{0.97308} & \textbf{1.321} \\
\hline
QIM & \multirow{3}{*}{$R=2$} & 37.567 & 0.89710 & 2.782 & 38.186 & 0.90803 & 2.591 & 38.595 & 0.91508 & 2.472 & 39.130 & 0.92360 & 2.323 & 39.514 & 0.92955 & 2.224 \\
CA-QIM &  & 39.537 & 0.93741 & 2.217 & 39.952 & 0.94153 & 2.115 & 40.025 & 0.94159 & 2.097 & 40.330 & 0.94411 & 2.023 & 40.392 & 0.94402 & 2.009 \\
DA-QIM &  & \textbf{39.568} & \textbf{0.93811} & \textbf{2.211} & \textbf{39.999} & \textbf{0.94237} & \textbf{2.104} & \textbf{40.295} & \textbf{0.94586} & \textbf{2.034} & \textbf{40.722} & \textbf{0.95010} & \textbf{1.936} & \textbf{40.943} & \textbf{0.95230} & \textbf{1.888} \\
\hline
\end{tabular}
\end{table*}

\subsection{Experimental Settings}

This section compares conventional QIM \cite{chen2001quantization}, CA-QIM \cite{mao2023content} and DA-QIM on MS COCO \cite{lin2014microsoft} and PASCAL VOC 2012 \cite{everingham2010pascal}, with $75$ $256\times256$ grayscale images from each dataset. Embedding uses the $8\times8$ block DCT, the eight mid-frequency coefficients at zigzag positions $11$ to $18$, a quantization step of $\Delta=8$, and ten percent of the blocks kept empty to handle the overflow caused by embedding, with $p_0=0.25$. The measured metrics are the peak signal-to-noise ratio (PSNR) in dB, the structural similarity (SSIM), the percent root-mean-square distortion (PRD) and the symbol error rate (SER), each averaged over the $150$ images unless stated otherwise.

\subsection{Labeling Example}

Fig. \ref{fig:map} shows the three labelings on one test image at $\mathbf{D}_{4}$ and $R=2$ bits per dimension, with (a) the test image and (b) its cost matrix $c_{i,j}$ on a logarithmic color scale, together with the pairs that each labeling selects. In Table \ref{tab:map}, $\mathrm{MSE}(\pi)$ is the expected distortion of \eqref{eq:mse} evaluated from the host statistics and the symbol prior before embedding, while PSNR, SSIM and PRD are measured on the watermarked image. DA-QIM attains the smallest $\mathrm{MSE}(\pi)$ and the best measured values of all three, $0.355$~dB above CA-QIM in PSNR, $0.004$ higher in SSIM and $0.08$ lower in PRD.

\subsection{Imperceptibility Analysis}

Table \ref{tab:lattice} reports the two rates on the five lattices. DA-QIM attains the best PSNR, SSIM and PRD on every lattice at both rates, except at $\mathbb{Z}$ with $R=1$, where it equals CA-QIM, both ahead of conventional QIM. At $R=2$ its PSNR lies between $39.568$ and $40.943$~dB, its SSIM between $0.93811$ and $0.95230$ and its PRD between $1.888$ and $2.211$. The margin over CA-QIM is $0.031$, $0.047$, $0.270$, $0.392$ and $0.551$~dB on $\mathbb{Z}$, $\mathbf{A}_{2}$, $\mathbf{A}_{3}$, $\mathbf{D}_{4}$ and $\mathbf{D}_{5}$, growing with the dimension, and at $R=1$ the margin is at most $0.108$~dB. All extractions are error-free without attack.

\begin{figure}[!t]
	\centering
	\subfloat[PSNR.]{\includegraphics[width=0.49\columnwidth]{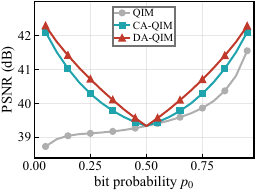}}%
	\hfil
	\subfloat[SSIM.]{\includegraphics[width=0.49\columnwidth]{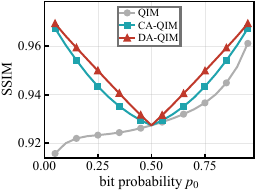}}
	\caption{PSNR and SSIM versus the bit probability $p_0$ at $\mathbf{D}_{4}$ and $R=2$.}
	\label{fig:p0}
\end{figure}

Fig. \ref{fig:p0} shows the PSNR and the SSIM versus $p_0$ at $\mathbf{D}_{4}$ and $R=2$. The three labelings coincide at $p_0=0.5$, where the bit probability is uniform, and the gain grows as $p_0$ departs from $0.5$, peaks near $p_0=0.2$ and $0.8$, and falls back towards the two ends of the sweep. The SSIM follows the same trend. At $p_0=0.25$ DA-QIM reaches $0.9499$ against $0.9434$ for CA-QIM, and the three curves meet at $0.9274$ where the prior is uniform, so the two panels show the same dependence on the symbol statistics.

\begin{figure}[!t]
	\centering
	\subfloat[MS COCO \cite{lin2014microsoft}.]{\includegraphics[width=0.49\columnwidth]{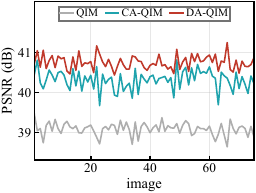}}%
	\hfill
	\subfloat[PASCAL VOC~2012 \cite{everingham2010pascal}.]{\includegraphics[width=0.49\columnwidth]{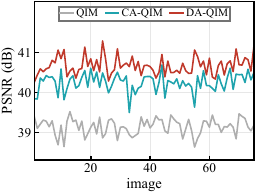}}
	\caption{Per-image PSNR at an embedding rate of \(R=2\) on each dataset.}
	\label{fig:gain}
\end{figure}

Fig. \ref{fig:gain} shows the per-image PSNR on the $150$ images of the two datasets. The gain is positive on every image and the PSNR stays above that of the other two methods, $0.427$~dB above CA-QIM on average, over $0.170$ to $1.432$~dB. The two datasets behave alike, with mean gains of $0.437$~dB on MS COCO and $0.418$~dB on PASCAL VOC~2012, so the improvement is not tied to the content of a particular dataset.

\subsection{Robustness Analysis}

\begin{figure}[!t]
	\centering
	\subfloat[Additive Gaussian noise.]{\includegraphics[width=0.49\columnwidth]{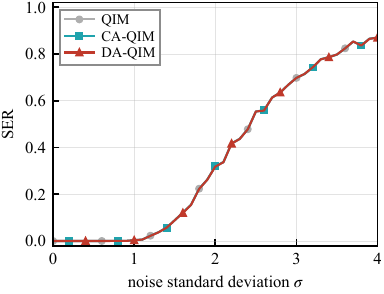}}%
	\hfill
	\subfloat[JPEG compression.]{\includegraphics[width=0.49\columnwidth]{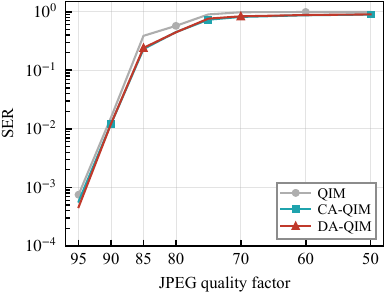}}
	\caption{SER under additive Gaussian noise and JPEG compression.}
	\label{fig:ser}
\end{figure}

Fig. \ref{fig:ser} shows the SER of the three methods under additive Gaussian noise and JPEG compression. The three curves almost coincide. The SER rises monotonically as the noise level grows or the quality factor decreases, at nearly the same rate for all three, which agrees with \eqref{eq:pe}, where the error probability is independent of the labeling.

\section{Conclusion}

This letter treats the labeling of QIM as an optimization object, whose expected distortion is the sum of the pairing costs built from the host statistics and the symbol prior, so minimum cost perfect matching reduces the embedding distortion. The labeling only re-pairs symbols with cosets and changes no coset quantizer or decision region, preserving the noise robustness. Experiments on two datasets show improved imperceptibility over conventional QIM and content-aware QIM, and the three methods almost coincide in symbol error rate under additive Gaussian noise and JPEG compression.

\balance
\bibliographystyle{IEEEtran}
\bibliography{references}

\end{document}